\documentclass[runningheads]{llncs}
\usepackage[T1]{fontenc}
\usepackage{lmodern}
\AtBeginDocument{\pdfpagewidth=210mm \pdfpageheight=297mm}
\usepackage{graphicx}
\usepackage[labelfont=bf,labelsep=period,font=small]{caption}
\usepackage[labelformat=parens,labelsep=space,labelfont=rm]{subcaption}
\usepackage{xcolor}
\usepackage{tikz}
\usepackage{amsmath,amssymb}
\usepackage{url}
\usepackage[nomain,acronym,nogroupskip]{glossaries}
\makenoidxglossaries
\newacronym{amt}{AMT}{asynchronous many-task}
\newacronym{api}{API}{application programming interface}
\newacronym{fft}{FFT}{fast Fourier transform}
\newacronym{agas}{AGAS}{Active Global Address Space}
\newacronym{mpi}{MPI}{Message Passing Interface}
\newacronym{tcp}{TCP}{Transmission Control Protocol}
\newacronym{lci}{LCI}{Lightweight Communication Interface}
\newacronym{ucx}{UCX}{Unified Communication X}
\newacronym{han}{HAN}{hierarchical autotuned}
\newacronym{pgas}{PGAS}{partitioned global address space}
\newacronym{xhc}{XHC}{XPMEM-based hierarchical collectives}
\graphicspath{{figures/}}
\definecolor{dissGray}{HTML}{808080}
\definecolor{dissRed}{HTML}{D6604D}
\definecolor{dissBlue}{HTML}{2166AC}

\newcommand{\hpx}{HPX}
\newcommand{\code}[1]{\texttt{#1}}

\definecolor{newGreen}{HTML}{006400}

\usepackage[hidelinks]{hyperref}

\begin{document}

\title{Rethinking Communication in HPX:\\Hierarchical Collectives at Scale}
\titlerunning{Rethinking Communication in HPX}

\author{Alexander Strack\inst{1} \and Anshuman Agrawal\inst{2} \and Hartmut Kaiser\inst{2} \and Dirk Pfl{\"u}ger\inst{1}}
\authorrunning{A. Strack et al.}
\institute{Institute for Parallel and Distributed Systems, University of Stuttgart, Stuttgart, Germany\\
\email{alexander.strack@ipvs.uni-stuttgart.de}\\
\email{dirk.pflueger@ipvs.uni-stuttgart.de}
\and
Louisiana State University, Baton Rouge, LA, USA\\
\email{asquare567@gmail.com}, \email{hkaiser@cct.lsu.edu}}

\maketitle

\begin{abstract}
The asynchronous many-task (AMT) runtime HPX routes every collective operation of its flat communicator through a single root locality, which limits scalability.
We complement this flat communicator with a hierarchical communicator that arranges the localities in a configurable $k$-nomial tree of unmodified flat sub-communicators. Applications switch by constructing a different communicator object.
While the tree is a standard algorithm, our contribution is to integrate it into the HPX runtime for all nine HPX collectives and to evaluate it on the MPI, LCI, and TCP parcelports.
For LCI, on 512 localities and with 4\,B messages, the hierarchical communicator speeds up all collectives except all-to-all by $8.0\times$ to $28.7\times$ over the flat communicator, and by up to $107\times$ over the flat communicator on MPI.
At 64\,KiB per locality on MPI, broadcast, reduce, and all-reduce speed up by $10\times$ to $198\times$.
However, this speedup does not translate to volume-bound collectives.
The best arity depends on the parcelport, and native MPI broadcast remains $20\times$ faster than the hierarchical communicator on LCI at 4\,B.
Overall, this work marks a first step towards reworking collective communication in HPX.
\end{abstract}

\section{Introduction}\label{sec:introduction}

\Gls{amt} runtime systems express a parallel program as a graph of small tasks that the runtime schedules dynamically~\cite{Thoman2018_amt_survey,Schuchart2026_amt_survey}.
\hpx{} is an \gls{amt} runtime that extends the C\texttt{++} standard parallelism model to distributed systems~\cite{Kaiser2020_hpx}.
Its collective communication layer groups the participating processes, called localities, in a communicator.
Before \hpx{}~2.0.0, a single root locality coordinates all collective communication within a communicator and handles incoming messages sequentially, so its message count grows linearly with the number of localities.
Earlier application studies, a distributed \gls{fft}~\cite{Strack2025_parcelports} and a radiation hydrodynamics code~\cite{Loiseau2025_hard,Strack2026_flecsi_hard}, attribute their degrading scaling at larger node counts to this flat single-root communicator implementation.
For the all-to-all collective of the distributed \gls{fft}, all exchanged data passes through a single root.
Similarly, the \hpx{} backend of FleCSI~\cite{Bergen_flecsi_2} relies on the all-to-all, all-reduce, broadcast, and all-gather collectives of \hpx{}.

This single-root bottleneck is an implementation deficiency of the \hpx{} communicator, not a limitation of the underlying asynchronous task model.
We address this deficiency at the runtime level with a hierarchical communicator for \hpx{} that distributes the communication workload across a configurable $k$-nomial tree of ordinary flat sub-communicators.
Applications opt in via the existing collective \gls{api} by constructing a hierarchical communicator instead of a flat one.
Our main contributions in this work are:
\begin{itemize}
  \item a hierarchical $k$-nomial communicator for \hpx{} that recursively builds from flat communicators and reuses the existing collective implementations without modification,
  \item a hierarchical variant of all nine \hpx{} data-exchange collectives, and
  \item an evaluation on up to 512 localities with the \gls{mpi}, \gls{lci}, and \gls{tcp} parcelports of \hpx{} against the flat communicator and native \gls{mpi}.
\end{itemize}

The remainder of this work is structured as follows.
\autoref{sec:related} positions our approach against collectives in \gls{mpi}, \hpx{}, and other \gls{amt} runtimes.
We describe the flat and hierarchical communicators, as well as our benchmark suite, in \autoref{sec:methods}.
\autoref{sec:results} then evaluates both communicators for varying locality counts and message sizes.
Lastly, in \autoref{sec:conclusion}, we conclude our work, state its limitations, and give an outlook on future work.

\section{Related Work}\label{sec:related}

\gls{amt} runtimes include Charm\texttt{++}~\cite{Kale1993_charmpp}, Legion~\cite{Bauer2012_legion}, StarPU~\cite{Augonnet2011_star_pu}, TTG~\cite{Bosilca2020_ttg}, and \hpx{}, and have been classified in~\cite{Thoman2018_amt_survey} and surveyed with their applications in~\cite{Schuchart2026_amt_survey}.
Task Bench~\cite{Slaughter2020_taskbench} quantifies the overheads of \hpx{} against Charm\texttt{++}~\cite{Wu2023_hpx_taskbench} and Itoyori~\cite{Lahnor2026_taskbench_itoyori_hpx} in synthetic benchmarks.
\hpx{} has been applied to astrophysics with Octo-Tiger~\cite{Marcello2021_octotiger,Daiss2019_octotiger_piz_daint_libfabric}, peridynamics~\cite{Diehl2020_hpx_peridynamics}, and distributed graph algorithms~\cite{Mohammadiporshokooh2026_hpx_graph}.
Prior \hpx{} studies additionally cover tiled Cholesky for Gaussian processes on CPUs and GPUs~\cite{Strack2023_cholesky,Helmann2026_gprat,Moellmann2026_gprat_gpu,Strack2026_gprat_sycl}, and \glspl{fft} in shared-memory, distributed, and RISC-V settings~\cite{Strack2024_hpxfft,Strack2026_fft_riscv}.

\hpx{} exchanges data between localities as parcels through a parcelport.
Besides the original \gls{tcp} and \gls{mpi} parcelports, \hpx{} offers an \gls{lci} parcelport, which outperformed the \gls{mpi} parcelport by up to $50\times$ in microbenchmarks and $2\times$ in an astrophysics application~\cite{Yan23_hpx_lci,Yan2025_hpx_lci_needs}.
Application studies identified the collectives as the bottleneck at scale: 
a distributed \gls{fft} built on all-to-all transposes benchmarks the three parcelports~\cite{Strack2025_parcelports}, and a radiation hydrodynamics code on the FleCSI framework~\cite{Loiseau2025_hard} compares \hpx{} with \gls{mpi}~\cite{Strack2026_flecsi_hard}.
Both report scaling that degrades at larger node counts or message sizes.

For \gls{mpi}~\cite{Mpi2025}, hierarchical collective algorithms primarily aim at topology awareness.
They map the levels of the communication tree onto the levels of the machine, most commonly by separating intra-node from inter-node communication, as the \gls{han} component of Open MPI~\cite{Luo2020_han} does with a sub-communicator for each.
The \gls{xhc} component uses shared memory for intra-node collectives, achieving up to $3\times$ speedups over flat intra-node communication~\cite{Katevenis2022_xhc}, and the ADAPT component relaxes synchronization between processes through an event-driven design~\cite{Luo2018_adapt}.
The tuned component instead selects among the algorithms in the coll framework based on message size and process count~\cite{Thakur2005_mpich_collectives,Bernholdt2024_ompi_exascale}.
The LogP~\cite{Culler1993_logp} and LogGP~\cite{Alexandrov1995_loggp} models show that tree-structured schedules trade per-message overhead at the root for additional hop-related latency, a tradeoff that our arity parameter exposes.

Regarding other \gls{amt} runtimes, Charm\texttt{++} performs reductions and broadcasts over spanning trees of processing elements inside the runtime, so applications never handle the tree~\cite{Acun2014_charmpp_practice}.
GASNet-EX and the UPC\texttt{++} library built on top of it provide team collectives with tree-based implementations for asynchronous \gls{pgas} programs~\cite{Bonachea2018_gasnet_ex,Bachan2019_upcxx}.
Tree-based collectives in \glspl{amt} are therefore established, and we do not claim the tree communicator construct itself as a new contribution.

\section{Methods}\label{sec:methods}

In this section, we describe how \hpx{} organizes collective communication, how the flat and hierarchical communicators differ, and how we benchmark them using our benchmark suite.

\subsection{Collective Communication in HPX}\label{sec:collectives}

Unlike \gls{mpi}, \hpx{} collectives serialize C\texttt{++} types automatically and address localities through the \gls{agas}.
As a result, \hpx{} adds a serialization step to every call.
In total, the collective communication library of \hpx{} provides nine data-exchange collectives: 

\begin{itemize}
    \item \emph{broadcast}: root-to-all replication,
    \item \emph{reduce}: all-to-root aggregation via an associative operator,
    \item \emph{scatter} and \emph{gather}: the root distributes or collects distinct chunks per participant,
    \item \emph{all-reduce}: every participant receives the reduced result,
    \item \emph{all-gather}: every participant receives every contribution,
    \item \emph{all-to-all}: every participant exchanges a distinct chunk with every other participant, and
    \item \emph{inclusive} and \emph{exclusive scan}: each participant receives the running reduction up to and including, or excluding, itself.
\end{itemize}

Similar to \gls{mpi}, \hpx{} collectives rely on communicators to identify the processes that participate.
\hpx{} offers two ways to use them: in the \emph{single-use} pattern, the basename overloads of every collective implicitly construct a fresh communicator for each call. 
In contrast, in the \emph{multi-use} pattern, the communicator-object overloads take a communicator constructed once by \code{hpx::\allowbreak collectives::\allowbreak create\_\allowbreak communicator} and reuse it.
A generation counter distinguishes successive asynchronous calls.

\subsection{Flat Communicator}\label{sec:flat}

\begin{figure}[!tb]
  \centering
  \begin{subfigure}[b]{0.47\textwidth}
  \centering
  \resizebox{\textwidth}{!}{%
    \begin{tikzpicture}[line cap=round, line join=round,
        every node/.style={font=\LARGE}]

      \draw[line width=1pt, rounded corners=6.6, fill=dissGray!20]
      (0.5,22.5) rectangle (23,21.25) node[pos=.5] {0-15};

      \draw[line width=1pt, fill=dissRed] (11.75,23.25) circle (0.75cm)
      node {0};

      \draw[line width=1pt, fill=dissRed] (0.5,8.75) circle (0.75cm) node {0};
      \foreach \x/\lbl in {2/1,3.5/2,5/3,6.5/4,8/5,9.5/6,11/7,
          12.5/8,14/9,15.5/10,17/11,18.5/12,20/13,21.5/14,23/15}{
          \draw[line width=1pt, fill=dissGray!30] (\x,8.75) circle (0.75cm) node {\lbl};
        }

      \foreach \x in {0.5,2,3.5,5,6.5,8,9.5,11,12.5,14,15.5,17,18.5,20,21.5,23}
      \draw[line width=1pt] (\x,9.5) -- (11.75,21.25);

    \end{tikzpicture}%
  }
  \caption{Flat.}
  \label{fig:comm-flat}
  \end{subfigure}\hfill
  \begin{subfigure}[b]{0.47\textwidth}
  \centering
  \resizebox{\textwidth}{!}{%
    \begin{tikzpicture}[line cap=round, line join=round, every node/.style={font=\LARGE}]
      \foreach \x/\lbl in {0/0-1,3/2-3,6/4-5,9/6-7,12/8-9,15/10-11,18/12-13,21/14-15}
      \draw[line width=1pt, rounded corners=6.6, fill=dissGray!20] (\x,11.5) rectangle ++(2.5,-1.25) node[pos=.5] {\lbl};
      \foreach \x/\lbl in {1.5/{0,\,2},7.5/{4,\,6},13.5/{8,\,10},19.5/{12,\,14}}
      \draw[line width=1pt, rounded corners=6.6, fill=dissGray!20] (\x,15) rectangle ++(2.5,-1.25) node[pos=.5] {\lbl};
      \foreach \x/\lbl in {4.5/{0,\,4},16.5/{8,\,12}}
      \draw[line width=1pt, rounded corners=6.6, fill=dissGray!20] (\x,18.75) rectangle ++(2.5,-1.25) node[pos=.5] {\lbl};
      \draw[line width=1pt, rounded corners=6.6, fill=dissGray!20] (10.5,22.5) rectangle ++(2.5,-1.25) node[pos=.5] {0,\,8};
      \draw[line width=1pt, fill=dissRed] (0.5,8.75) circle (0.75cm) node {0};
      \foreach \x/\lbl in {3.5/2,9.5/6,15.5/10,21.5/14}{
          \draw[line width=1pt, fill=dissBlue!40] (\x,8.75) circle (0.75cm) node {\lbl};
        }
      \foreach \x/\lbl in {6.5/4,18.5/12}{
          \draw[line width=1pt, fill=dissBlue!65] (\x,8.75) circle (0.75cm) node {\lbl};
        }
      \draw[line width=1pt, fill=dissBlue!90] (12.5,8.75) circle (0.75cm) node {8};
      \foreach \x/\lbl in {2/1,5/3,8/5,11/7,14/9,17/11,20/13,23/15}{
          \draw[line width=1pt, fill=dissGray!30] (\x,8.75) circle (0.75cm) node {\lbl};
        }
      \draw[line width=1pt, fill=dissRed] (1.25,12.25) circle (0.75cm) node {0};
      \foreach \x/\lbl in {4.25/2,10.25/6,16.25/10,22.25/14}{
          \draw[line width=1pt, fill=dissBlue!40] (\x,12.25) circle (0.75cm) node {\lbl};
        }
      \foreach \x/\lbl in {7.25/4,19.25/12}{
          \draw[line width=1pt, fill=dissBlue!65] (\x,12.25) circle (0.75cm) node {\lbl};
        }
      \draw[line width=1pt, fill=dissBlue!90] (13.25,12.25) circle (0.75cm) node {8};
      \draw[line width=1pt, fill=dissRed] (2.75,15.75) circle (0.75cm) node {0};
      \foreach \x/\lbl in {8.75/4,20.75/12}{
          \draw[line width=1pt, fill=dissBlue!65] (\x,15.75) circle (0.75cm) node {\lbl};
        }
      \draw[line width=1pt, fill=dissBlue!90] (14.75,15.75) circle (0.75cm) node {8};
      \draw[line width=1pt, fill=dissRed] (5.75,19.5) circle (0.75cm) node {0};
      \draw[line width=1pt, fill=dissBlue!90] (17.75,19.5) circle (0.75cm) node {8};
      \draw[line width=1pt, fill=dissRed] (11.75,23.25) circle (0.75cm) node {0};
      \foreach \xa/\xb in {0.5/1.25,2/1.25,3.5/4.25,5/4.25,6.5/7.25,8/7.25,9.5/10.25,11/10.25,
          12.5/13.25,14/13.25,15.5/16.25,17/16.25,18.5/19.25,20/19.25,21.5/22.25,23/22.25}
      \draw[line width=1pt] (\xa,9.5) -- (\xb,10.25);
      \foreach \xa/\xb in {1.25/2.75,4.25/2.75,7.25/8.75,10.25/8.75,13.25/14.75,16.25/14.75,19.25/20.75,22.25/20.75}
      \draw[line width=1pt] (\xa,13) -- (\xb,13.75);
      \foreach \xa/\xb in {2.75/5.75,8.75/5.75,14.75/17.75,20.75/17.75}
      \draw[line width=1pt] (\xa,16.5) -- (\xb,17.5);
      \foreach \xa in {5.75,17.75}
      \draw[line width=1pt] (\xa,20.25) -- (11.75,21.25);
    \end{tikzpicture}%
  }
  \caption{Hierarchical with arity~2.}
  \label{fig:comm-hier}
  \end{subfigure}
  \caption{Communicators for 16 localities with locality~0 as global root in red. In (b), boxes list the members of the four levels, the leftmost member is the sub-root (blue, darker on higher levels), and leaves are gray.}
  \label{fig:communicators}
\end{figure}
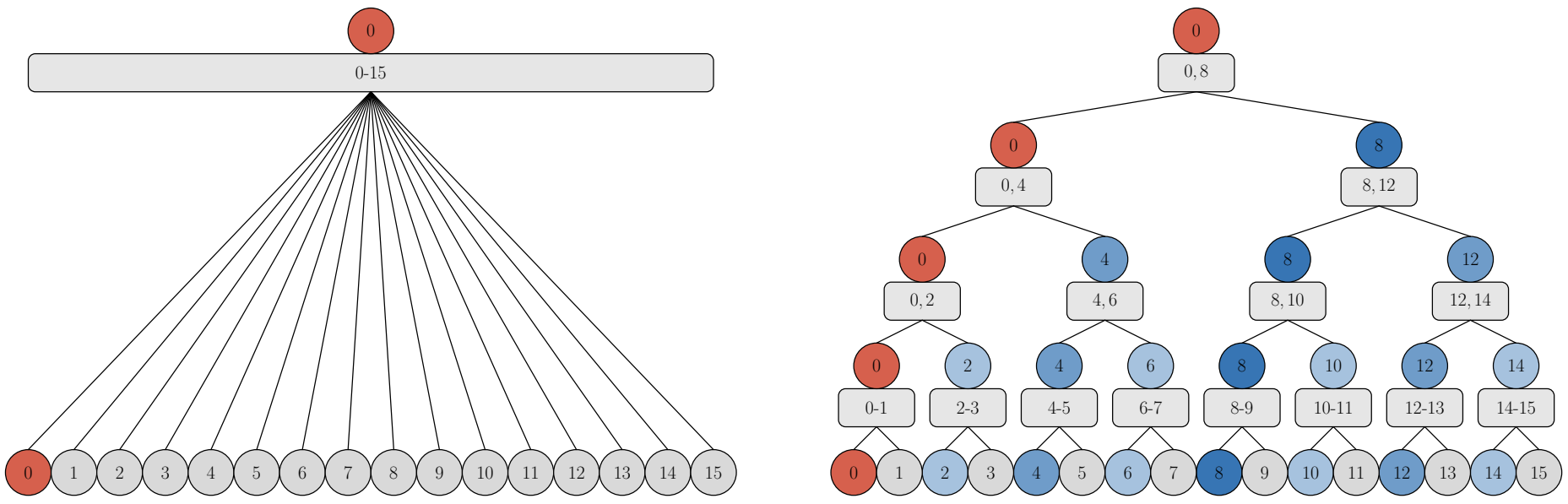

In the existing flat communicator, the root locality coordinates communication across all others.
For a reduce over $N$ localities, the root receives $N-1$ parcels, the messages that \hpx{} exchanges between localities, and for a broadcast or scatter, it sends $N-1$ parcels.
In both cases, the parcel count of the root scales as $\mathcal{O}(N)$, as \autoref{fig:comm-flat} shows for 16 localities.

\subsection{Hierarchical Communicator}\label{sec:hier}

We rejected the idea of delegating the collectives directly to \gls{mpi}, as it would confine efficient collectives to the \gls{mpi} parcelport.
Instead, we construct the tree from ordinary flat \hpx{} communicators, created by the same factory and registered in \gls{agas} in the same way, so that every level communicates via \hpx{} parcels.

Thus, the hierarchical communicator replaces the flat single-root topology with a tree of sub-communicators.
The \emph{arity}~$k$ of the tree is configurable and defaults to~2.
Each sub-communicator has its own root, its \emph{sub-root}.
The root of the top-level communicator is the \emph{global root}.
Every other sub-root is also a non-root member of its parent communicator, and the remaining localities, the \emph{leaves}, are non-root members of exactly one communicator.
This tree structure distributes the communication workload across $\lceil \log_k N \rceil$ levels.
Every communicator has at most $k$ members, so its root exchanges at most $k-1$ messages per collective phase.
The global root belongs to one communicator at every level and handles up to $(k-1)\lceil \log_k N \rceil$ messages in total, far fewer than the $N-1$ messages of the flat communicator.
For $N$ a power of $k$, this is the $k$-nomial tree, which generalizes the binomial tree that MPICH uses for short-message broadcast~\cite{Thakur2005_mpich_collectives}.
\autoref{fig:comm-hier} illustrates the arity-2 hierarchical topology for 16 localities.
For every locality, the tree is constructed by recursing over contiguous locality ranges, starting from the full range $[0, N-1]$ of $N$ localities.
We call the locality that roots the communicator of a range the \emph{leader} of that range: the global root if the range contains it, and the leftmost locality otherwise.
If the range contains at most $k$ localities, the recursion terminates with a flat communicator over the entire range.
Otherwise, the range is partitioned into $k$ contiguous groups of near-equal size.

Reduce aggregates values bottom-up, as sub-roots merge the partial results of their children, whereas broadcast disseminates data top-down.
Gather collects data bottom-up, and scatter distributes chunks top-down.
Unlike reduce, neither operation can merge chunks into a smaller result.
Instead, each sub-root concatenates the chunks of its subtree and forwards them as one message to the next level.
Thus, the global root exchanges only $k-1$ messages per level, yet each message still carries all $N-1$ remote chunks.
All-reduce combines a reduce with a broadcast, and all-gather combines a gather with a broadcast. 
In contrast, optimized \gls{mpi} implementations use algorithms such as recursive doubling that avoid routing all data through a single root~\cite{Thakur2005_mpich_collectives}, which we leave to future work.
Inclusive and exclusive scan compose a gather, a local computation of the running reduction, and a scatter.
For all-to-all, every locality needs a distinct chunk from every other locality.
Two tree passes would route every chunk through the global root.
Instead, our scheme first gathers the contributions of each of the $k$ top-level sub-trees at its sub-root.
These sub-roots then exchange the chunks via a single flat all-to-all over the top-level communicator and finally scatter the received chunks back down each sub-tree.

Existing applications can construct the hierarchical communicator via the \code{hpx::\allowbreak collectives::\allowbreak create\_\allowbreak hierarchical\_\allowbreak communicator} factory function, which takes a global root argument, locality~0 by default.
If the global root equals the root of the flat communicator it replaces, code that uses communicator objects changes only the communicator type.
Call sites that use the single-use pattern must first switch to a communicator object.
Additionally, a flat-fallback threshold, 16 by default in \hpx{}~2.0.0, applies to the total locality count. Below it, the hierarchical communicator collapses to a single flat communicator.

\subsection{Collective-Bench}\label{sec:bench}

We evaluate all nine collectives using Collective-Bench, a benchmarking suite for \gls{mpi} and \hpx{} collectives that we developed as part of this work.
Its \hpx{} side became part of the \hpx{} repository\footnote{\url{https://github.com/STEllAR-GROUP/hpx/blob/master/libs/full/collectives/tests/performance/benchmark_collectives.cpp}, accessed \today.}.
Collective-Bench is publicly available under the Boost Software License~1.0\footnote{\url{https://github.com/constracktor/Collective-Bench}, accessed \today.}.

On the \hpx{} side of the benchmark, every collective repetition starts with an \hpx{} barrier, a flat barrier for the flat series and a hierarchical barrier of the same arity for the hierarchical series.
Each locality then times the collective until its own result is ready, and we record the maximum over all localities. Hence, a broadcast ends when the last locality has received its data.
The single-use series constructs its communicator inside the timed region, whereas the other series construct theirs before the timed loop.
Configurable warm-up and cooldown iterations wrap the timed repetitions to reduce jitter.
The \gls{mpi} side of the benchmark follows the same scheme with \code{MPI\_Barrier}, \code{MPI\_Wtime} around the collective alone, and an \code{MPI\_MAX} reduction of the per-rank times.
Both benchmarks exchange integers, verify the result of every repetition, and take the collective, message size, localities per node, arity, and repetition counts as parameters.
The \gls{mpi} side allows selecting the algorithm of Open MPI's tuned collective component.
We report the default setting, where Open MPI selects the algorithm itself.

\section{Results}\label{sec:results}

We collected all measurements with a pre-release build of \hpx{}~2.0.0 on a 16-node cluster. 
Hardware specifications and software versions used can be found in the reproducibility section.
We place 32 single-threaded localities on each node to simulate larger scales with a limited number of nodes. 
As a result, every locality count is a power of two, and 512 localities occupy 16 nodes.
We ran every benchmark on the \gls{mpi}, \gls{lci}, and \gls{tcp} parcelports, comparing the flat single-use and multi-use communicators with the hierarchical communicator at its default arity~2 and at arity~8.
Each job runs three warm-up and cooldown runs and ten timed repetitions.
Every datapoint is the median over five replicate jobs of the per-job median, with error bars spanning the fastest and slowest of all 50 repetitions.
Every figure also plots a raw \gls{mpi} reference curve from the \gls{mpi} side of the benchmark, which calls the native collectives of Open MPI directly and bypasses the \hpx{} runtime entirely.
For the raw \gls{mpi} reference, we use 1\,000 timed repetitions with three warm-up and cooldown repetitions, across five replicate jobs per point, due to higher variance at low runtimes.

\subsection{Parcelports Across Locality Scaling}\label{sec:res:loc}

\begin{figure}[!t]
  \centering
  \includegraphics[width=\textwidth]{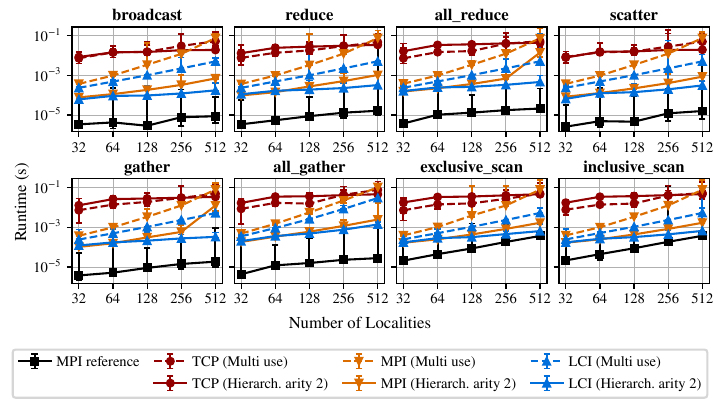}
  \caption{Locality scaling of eight \hpx{} collectives at 4\,B (one integer) per locality for the \gls{tcp} (red), \gls{mpi} (orange), and \gls{lci} (blue) parcelports, comparing the flat multi-use communicator (dashed) with the hierarchical communicator at arity~2 (solid) and the raw \gls{mpi} reference (black).}
  \label{fig:loc4b}
\end{figure}

\begin{figure}[!t]
  \centering
  \includegraphics[width=\textwidth]{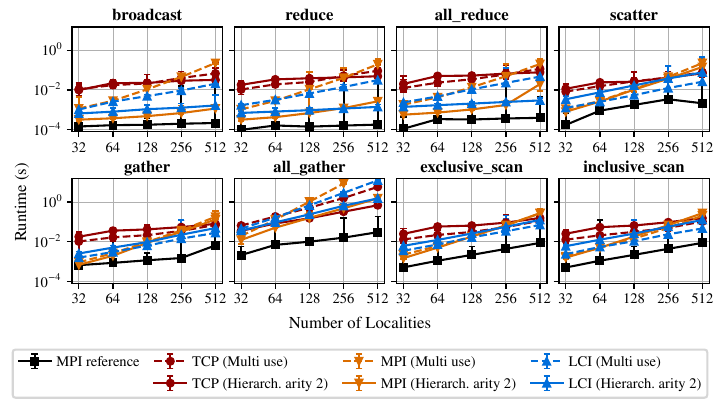}
  \caption{Locality scaling of eight \hpx{} collectives at 64\,KiB per locality, with the same layout and colors as in \autoref{fig:loc4b}.}
  \label{fig:loc64k}
\end{figure}

In this study, we compare the hierarchical communicator at its default arity of 2 with the flat multi-use communicator from 32 to 512 localities, for eight collectives shown in the figures and for all-to-all in the text.
Each locality contributes the same message, so the aggregate volume grows with the number of localities.
We run them at 4\,B (one integer) and at 64\,KiB ($16\,384$ integers) per locality, shown in \autoref{fig:loc4b} and \autoref{fig:loc64k}.

The runtime of the flat multi-use communicator grows rapidly with the locality count, and the rate of growth depends on the parcelport.
On \gls{lci}, its broadcast runtime rises from $0.24$\,ms at 32 localities to $5.0$\,ms at 512, a factor of $21$ for a $16\times$ increase in the number of localities.
The cost per root message stays nearly constant at $7.6$ to $9.9\,\mu\mathrm{s}$.
On \gls{mpi}, the same broadcast rises from $0.37$\,ms to $75$\,ms, a factor of $203$, because the cost per root message itself grows from $12\,\mu\mathrm{s}$ to $147\,\mu\mathrm{s}$.
The hierarchical communicator removes most of this growth, as its broadcast rises only from $0.062$\,ms to $0.18$\,ms on \gls{lci} and from $0.078$\,ms to $0.70$\,ms on \gls{mpi}.

Compared with the fastest flat configuration, which is \gls{lci} for all nine collectives at 512 localities, the new hierarchical communicator speeds up the eight shown collectives by factors ranging from $8.0\times$ for inclusive scan to $28.7\times$ for broadcast.
Against the flat communicator on \gls{mpi}, broadcast speeds up by $107\times$, scatter by $88\times$, and reduce by $72\times$.
All-reduce and gather gain factors of $5.2\times$ and $6.3\times$ on \gls{mpi}, because their hierarchical runtimes increase by about $20\times$ between 256 and 512 localities, whereas broadcast, reduce, and scatter double.
On \gls{tcp} at 512 localities, the median speedups range from $1.05\times$ to $2.73\times$, and the min-max intervals overlap for all shown collectives.
All-to-all, which the figures omit, speeds up by $2.6\times$ on \gls{mpi} but slows down by $5\%$ on \gls{lci} at 512 localities, consistently across all five replicate jobs.
This pattern suggests that communication volume, rather than the message count at the root, bounds all-to-all communication.

\autoref{fig:loc64k} repeats the sweep at 64\,KiB per locality, where the gain depends more strongly on the collective.
At 512 localities on \gls{mpi}, broadcast speeds up by $198\times$, reduce by $74\times$, and all-reduce by $10\times$, whereas gather, scatter, and both scans change by only $0.75\times$ to $1.6\times$.
On \gls{lci}, the new hierarchical communicator is, with default settings, slower for scatter ($0.34\times$), gather ($0.57\times$), and both scans ($0.55\times$ and $0.37\times$).
Meanwhile, broadcast, reduce, and all-reduce are $12\times$ to $22\times$ faster.

The raw \gls{mpi} reference shows the remaining headroom in both figures.
At 4\,B, native \gls{mpi} broadcast takes $3.4\,\mu\mathrm{s}$ at 32 localities and $8.8\,\mu\mathrm{s}$ at 512, against which the flat \hpx{} communicator over \gls{mpi} is $108\times$ slower at 32 localities and about $8\,600\times$ slower at 512.
The hierarchical communicator closes that gap, but at 512 localities, it is still $80\times$ slower for the \gls{mpi}, $20\times$ slower for the \gls{lci}, and about $2\,200\times$ slower for \gls{tcp} parcelport.
This residual gap is inherent to the current communicator architecture of \hpx{}, which resolves a global \gls{agas} address, constructs a future, and serializes the payload on every call.

\subsection{Message-Size Scaling}\label{sec:res:msg}

\begin{figure}[!t]
  \centering
  \includegraphics[width=\textwidth]{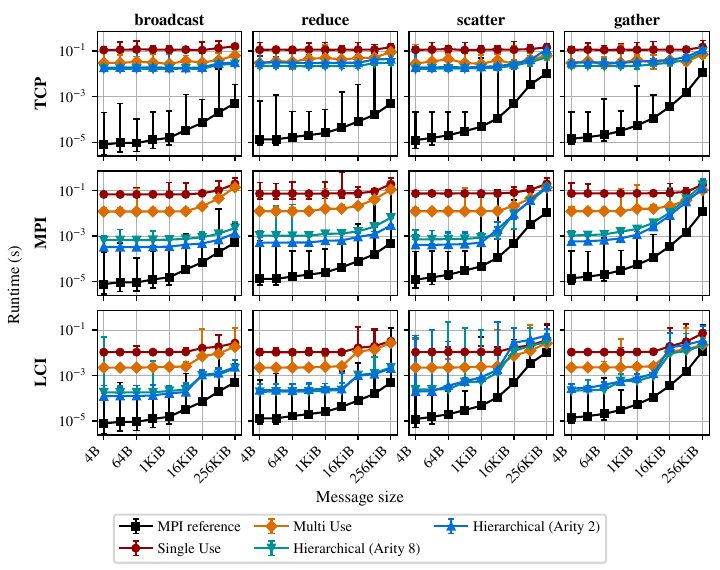}
  \caption{Message-size sweep of four \hpx{} collectives at 256 localities on the \gls{mpi}, \gls{lci}, and \gls{tcp} parcelports, comparing the single-use (red) and multi-use (orange) flat communicators with the hierarchical communicator at arity~8 (teal) and arity~2 (blue) and the raw \gls{mpi} reference (black).}
  \label{fig:msg-mpi}
\end{figure}

We sweep the per-locality message size from 4\,B (one integer) to 256\,KiB ($65\,536$ integers).
\autoref{fig:msg-mpi} shows four collectives on all three parcelports, and the text discusses the remaining collectives.

The \emph{single-use penalty}, i.e., the median per-call difference between the single-use and multi-use runs across all nine collectives, is $62$\,ms on \gls{mpi}, $71$\,ms on \gls{tcp}, and $6$\,ms on \gls{lci} for sizes up to 16\,KiB.
Runtime remains nearly constant until the payload term exceeds the fixed per-call cost, and the crossover point varies sharply by parcelport.
On \gls{lci}, broadcast, reduce, and all-reduce at arity~2 stay steady through 4\,KiB and then jump by a factor of about $4$ to $6$ in a single step at 16\,KiB.
Scatter, gather, and thus both scans jump by a factor of up to $15$ in the same step.
The 8\,KiB zero-copy threshold of \hpx{} and the 8\,KiB eager packet size of \gls{lci} plausibly explain this step.

On \gls{mpi}, arity~2 raises broadcast from $0.33$\,ms at 4\,B to only $1.3$\,ms at 256\,KiB, a factor of $4.0$, and reduce by a factor of $5.7$.
In contrast, scatter rises from $0.41$\,ms to $146$\,ms, a factor of $357$, and gather from $0.58$\,ms to $124$\,ms, a factor of $215$.
The hierarchical communicator reduces the number of messages each locality handles, but not the data volume that reaches the root.
This is consistent with a split between message-count-bound and volume-bound collectives.

No single arity performs best across all three parcelports.
In the following comparison, an arity wins a point only if all five of its replicate-job medians lie below those of the other arities.
Across all 81 points, that is, nine collectives at nine message sizes, arity~2 wins at 73 on \gls{mpi}, whereas arity~8 wins at 78 on \gls{tcp} and at 56 on \gls{lci}.

\section{Conclusion}\label{sec:conclusion}

In this work, we complemented the flat single-root communicator of \hpx{} with a hierarchical communicator that builds a $k$-nomial tree from unmodified flat sub-communicators.
At 4\,B and 512 localities, it speeds up eight of the nine collectives by $8.0\times$ to $28.7\times$ over the fastest flat configuration on \gls{lci} and by up to $107\times$ over the flat communicator on the \gls{mpi} parcelport.
On \gls{tcp}, the gains are small and lie within the run-to-run spread.
However, raw \gls{mpi} broadcast remains $20\times$ faster than the hierarchical one on the \gls{lci} parcelport.
The actual benefit depends on the parcelport and the arity, as arity~2 is ahead of arity~8 on \gls{mpi} whereas arity~8 is ahead on \gls{tcp} and \gls{lci}. Volume-bound collectives, such as all-to-all, benefit the least or not at all.

Multiple limitations bound these conclusions.
First, we run 32 single-threaded localities per node to simulate larger scales on a single 16-node cluster.
We route intra-node traffic through the parcelports and leave each locality with only one worker thread so that performance may be lower than with multi-threaded localities per node.
Second, we measure no end-to-end application performance.
Finally, the scans, all-reduce, and all-gather, while faster at 4\,B, still route all data through the global root, not alleviating one of the initial bottlenecks.

Further work includes diagnosing the growing per-message cost on the \gls{mpi} parcelport and re-benchmarking the \gls{fft} and radiation hydrodynamics applications with multi-threaded localities on more nodes.
Moreover, our results still show significant overhead compared to raw \gls{mpi}.
We plan to investigate runtime and communication modifications to further reduce this overhead.
Additionally, this work uses only algorithms based on the hierarchical communicator. 
However, volume-bound collectives may benefit from non-hierarchical algorithms such as recursive doubling or pairwise all-to-all communication.

\subsubsection*{Reproducibility}
Each node of the 16-node benchmark cluster holds two AMD EPYC~7352 processors (Zen~2) with 48 physical cores in total and 256\,GB of DDR4 memory, and the nodes are connected by InfiniBand HDR at 200\,Gb/s.
We built \hpx{} and the \gls{mpi} reference benchmark with GCC~14.2.0 in release mode.
We linked them against Open MPI~5.0.5, \gls{ucx}~1.17.0, and hwloc~2.11.2.
For \hpx{}, CMake fetched Boost and \gls{lci} with its ibverbs backend in the default versions of \hpx{}~2.0.0.
The software version and benchmark scripts are available as Collective-Bench v0.1.0\footnote{\url{https://github.com/constracktor/Collective-Bench/releases/tag/v0.1.0}, accessed \today.}.

\subsubsection*{AI Use Disclosure}
The generative AI tools Grammarly~\cite{grammarly} and Claude~\cite{claude} were utilized in the preparation of this manuscript, including generating draft text and assisting with clarity, grammar, and overall coherence.
All technical content, data analyses, and research findings were conceived and developed independently by the authors.
AI-assisted outputs were carefully reviewed, verified, and edited by the authors to ensure factual accuracy, interpretive rigor, and scholarly integrity.

\bibliographystyle{splncs04}
\bibliography{main}
\end{document}